\documentclass[11pt,a4paper]{article}

\usepackage[utf8]{inputenc}
\usepackage[T1]{fontenc}
\usepackage{lmodern}
\usepackage[margin=1in]{geometry}
\usepackage{amsmath,amssymb,bm}
\usepackage{graphicx}
\usepackage{booktabs}
\usepackage[numbers,sort&compress]{natbib}
\usepackage[colorlinks=true,linkcolor=blue,citecolor=blue,urlcolor=blue]{hyperref}
\usepackage{enumitem}

\title{Beyond Elo: Game-theoretic chess rating systems with skill-dependent draw propensity}

\author{E. Boattini\thanks{Electronic mail: \href{mailto:emanuele.boattini@gmail.com}{emanuele.boattini@gmail.com}}\\
}

\date{\today}

\begin{document}

\maketitle

\begin{abstract}
Paired-comparison rating systems are widely used to infer latent competitor strength from head-to-head outcomes across games, sports, and online matchmaking platforms. Most implemented systems reduce ternary results to a scalar expected score, treating a draw as half a win and half a loss regardless of absolute player strength. In chess, however, draw frequencies vary non-monotonically with skill, dipping at intermediate proficiency before rising steadily as play approaches optimality. In this article, we derive a closed-form, two-regime parameterization of skill-dependent draw propensity from quantal response equilibrium and boundary conditions of zero-sum play, embedding it within both the Rao--Kupper and Davidson paired-comparison frameworks. The resulting formulation captures both high-skill blunder avoidance and low-skill conversion failure, recovers log-linear strength-dependent Davidson models as an asymptotic limit, and yields online gradient rating updates with regime-dependent draw adjustments. Using over two million rated online games, we demonstrate that the proposed models reproduce the empirical U-shaped draw profile across different time controls and improve out-of-sample outcome calibration relative to constant-tie and log-linear baselines.
\end{abstract}

\section{Introduction}

Quantitative rating systems are foundational to modern competitive games, sports, and online matchmaking platforms. By inferring latent player strength from sequential match results, these systems enable balanced pairing, tournament seeding, qualification standards, match-outcome forecasting, and competitive performance tracking. Competitive chess has long served as the primary testing ground for paired-comparison rating methodologies, spanning from the adoption of the Elo system \citep{Elo1978} to modern dynamic Bayesian frameworks such as Glicko \citep{Glickman1999} and TrueSkill \citep{HerbrichEtAl2006}.

Despite their practical success, classical Elo-type systems share a fundamental structural limitation: they reduce ternary match outcomes (win, draw, and loss) to a single scalar expected score. While this simplification makes rating updates computationally straightforward, it discards critical information about how games actually end. In particular, standard expected-score models cannot separate the probability of a draw from the probabilities of decisive victories, nor can they account for the fact that draw frequencies vary substantially with absolute player skill. Empirical records across online and over-the-board chess demonstrate that draw rates follow a pronounced non-monotonic pattern: draws are relatively elevated among beginners due to mutual failures to execute basic checkmates, decline at intermediate ratings as players master elementary conversion techniques, and rise steadily toward unity among grandmasters and top computer engines. This high-skill convergence reflects the existence of a definite game-theoretic value guaranteed by Zermelo's theorem \citep{Zermelo1913} and formalized in early computer chess literature \citep{Shannon1950,Allis1994}. Specifically, it supports the longstanding conjecture that chess, much like checkers \citep{SchaefferEtAl2007}, should be a theoretical draw under perfect play.

In this article, we develop a family of ternary paired-comparison rating systems that directly model win, draw, and loss probabilities while grounding draw propensity in behavioral game theory. Rather than choosing a skill-dependent draw parameter heuristically, we derive its functional form from first principles using quantal response equilibrium (QRE) \citep{McKelveyPalfrey1995}, sequential endgame conversion dynamics, and asymptotic boundary conditions of zero-sum play, showing that the exact same game-theoretic mechanism extends both the cumulative logistic model of \citet{RaoKupper1967} and the multinomial geometric-mean model of \citet{Davidson1970}. In both frameworks, our formulation captures high-skill blunder avoidance and low-skill conversion failure within a single closed-form expression, recovers the phenomenological log-linear tie specification of \citet{Glickman2025a} as an explicit asymptotic limit, and yields exact gradient-based online rating updates whose behavior adapts naturally across skill regimes. Tested across two million rated online games, both game-theoretic extensions capture the empirical U-shaped draw trajectory and significantly outperform constant-tie and monotonic log-linear baselines out of sample across both low- and high-skill regimes.

The remainder of this article is organized as follows. Section~\ref{sec:limitations} formalizes the mathematical limitations of classical Elo-type rating systems, and Section~\ref{sec:related} reviews prior statistical models for paired comparisons with ties. In Section~\ref{sec:theory}, we introduce the generalized Rao--Kupper and Davidson outcome formulations, establish boundary conditions for drawn zero-sum games, derive the unified two-regime draw propensity from quantal response equilibrium and endgame conversion, and compare the structural properties of the two resulting models. In Section~\ref{sec:updates}, we obtain the corresponding stochastic gradient update rules, discuss their scale-anchoring dynamics across skill tiers, and show how Glickman's log-linear Davidson specification emerges in the high-conversion, small-mismatch regime. Finally, Section~\ref{sec:empirical} validates the framework empirically on online games (first across stratified equal-rating pairings under Rapid and Blitz time controls, and then via out-of-sample probability calibration on unconstrained pairings), and Section~\ref{sec:conclusion} concludes with directions for future work.

\section{Limitations of classical Elo-type systems}
\label{sec:limitations}

Classical Elo rating systems \citep{Elo1978} are grounded in the Bradley--Terry paired-comparison model \citep{BradleyTerry1952}. Let $r_i, r_j \in \mathbb{R}$ denote the latent ratings of players $i$ and $j$ in natural logit units\footnote{Related to the traditional $400$-point Elo scale via $R_{\mathrm{Elo}} = R_0 + \frac{400}{\ln 10} r$, where $R_0$ is an arbitrary reference anchor (typically $1500$).}. Scoring a win as $1$, a draw as $0.5$, and a loss as $0$, the expected score of player $i$ against player $j$ is modeled solely as a logistic function of their rating difference:
\begin{equation}
E(O_{ij}) = \sigma(r_i - r_j) = \frac{1}{1 + e^{-(r_i - r_j)}}.
\label{eq:elo_expected}
\end{equation}
Following an observed game outcome $O_{ij} \in \{1, 0.5, 0\}$, ratings are updated linearly in proportion to the prediction error:
\begin{equation}
\Delta r_i = K\frac{\partial \ln E}{\partial r_i} = K \big(O_{ij} - E(O_{ij})\big), \qquad \Delta r_j = -\Delta r_i,
\label{eq:elo_update}
\end{equation}
where $K > 0$ is a step-size constant controlling rating volatility. While Eqs.~\eqref{eq:elo_expected} and \eqref{eq:elo_update} offer an elegant estimator of relative rank order, collapsing ternary outcomes into a single expected score creates three structural deficiencies in draw-rich games:

\begin{itemize}

\item\emph{Non-identifiability of ternary outcome probabilities:} Because Eq.~\eqref{eq:elo_expected} specifies only the first moment $E(O_{ij})$ of the outcome distribution, infinitely many distributions map to the same expected score. For two equally rated players, i.e.\ for $r_i = r_j$, the Elo system predicts $E(O_{ij}) = 0.5$, leaving it impossible to distinguish a sharp, decisive pairing with $P(1) = P(0) = 0.5$ from a near-certain draw with $P(0.5) \approx 1$.

\item\emph{Translation-invariance of draw updates:} For any fixed rating gap $\Delta r = r_i - r_j$, both $E(O_{ij})$ in Eq.~\eqref{eq:elo_expected} and the draw rating adjustment $\Delta r_i = K(0.5 - \sigma(\Delta r))$ in Eq.~\eqref{eq:elo_update} depend exclusively on $\Delta r$ and are invariant under uniform shifts of the rating scale ($r_k \mapsto r_k + C$). Implicitly, a draw between two novices rated $800$ and $900$ produces the exact same rating transfer (and therefore is assumed to carry the exact same statistical surprise) as a draw between two grandmasters rated $2600$ and $2700$.

\item\emph{Inconsistency with empirical draw dynamics and optimal play:} In real chess populations, draw probability is neither constant nor monotonic in rating. At very low skill levels, frequent failures to convert winning material advantages (through e.g.\ mutual material depletion, accidental stalemates, or threefold repetitions) elevate draw rates above those observed among intermediate players. Conversely, as skill increases toward master and computer-engine levels, declining blunder rates cause draw frequencies to rise steadily, reflecting convergence toward the conjectured draw under optimal play \citep{Shannon1950}. Any rating system that ignores absolute rating levels fails to capture both the low-skill conversion-failure regime and the high-skill asymptotic draw limit.
\end{itemize}

Addressing these three limitations requires moving from a scalar expected-score model to an explicit ternary probability model whose draw mechanism depends directly on the absolute ratings of both competitors.

\section{Related work}
\label{sec:related}

The statistical modeling of paired comparisons with ties traces back to two classical extensions of the Bradley--Terry model \citep{BradleyTerry1952}. \citet{RaoKupper1967} introduced a constant cumulative-link threshold parameter $d > 0$ around the latent performance difference, defining win, tie, and loss probabilities via shifted logistic cumulative distribution functions. \citet{Davidson1970} proposed an alternative axiomatic formulation in which the probability of a tie is proportional to the geometric mean of the win and loss probabilities. More recently, \citet{BakerScarf2020} derived tie-accommodating paired-comparison models from discrete order-statistic distributions, while \citet{AmeliEtAl2025} generalized pairwise tie thresholds to heterogeneous competitor-specific parameters in large-scale evaluation benchmarks.

In competitive sports and games, dynamic Bayesian extensions such as Glicko \citep{Glickman1999} and TrueSkill \citep{HerbrichEtAl2006} track time-varying skill uncertainty, with TrueSkill incorporating a fixed Gaussian cumulative draw margin. However, standard implementations of both Rao--Kupper and Davidson models treat the tie parameter as a global constant across all skill levels. Very recently, \citet{Glickman2025a, Glickman2025b} relaxed this assumption in chess by extending the Davidson framework so that log-tie propensity (alongside white/black order effects) varies linearly with the players' average strength, embedding this specification within a dynamic Bayesian rating system to capture rising draw rates in tournament and correspondence play. While Glickman's approach models monotonic tie growth phenomenologically as a linear function of mean rating, our contribution bridges statistical paired-comparison theory and behavioral game theory: by linking latent ratings to QRE precision parameters \citep{McKelveyPalfrey1995} and sequential endgame conversion dynamics, we obtain an analytically grounded, two-regime tie propensity that applies equally to the Rao--Kupper and Davidson families and captures non-monotonic draw dynamics across the full skill spectrum.

A complementary line of research bypasses match outcomes altogether to estimate playing strength directly from move-level decision quality. By benchmarking human moves against computer-engine evaluations, move-quality models \citep{DiFattaEtAl2009, ReganHaworth2011} treat players as stochastic agents whose likelihood of choosing a suboptimal move decays with its evaluation loss. The resulting ``Intrinsic Performance Ratings'' (IPRs) map move-error sensitivity onto the Elo rating scale, providing an absolute benchmark to test for rating drift across eras and isolated player pools \citep{ReganEtAl2012}. While IPR frameworks require computationally intensive move-by-move engine analysis, our QRE derivation leverages the same underlying link between rating and move-selection precision to recover an intrinsic skill anchor directly from ternary match results.

\section{Theoretical framework}
\label{sec:theory}

In this section, we construct our game-theoretic ternary rating framework across both classical paired-comparison families. We begin in Sec.~\ref{subsec:base_theory} by formulating the generalized Rao--Kupper and Davidson outcome probabilities and establishing their shared asymptotic boundary conditions. We then derive the high-skill blunder-avoidance propensity via quantal response equilibrium in Sec.~\ref{subsec:qre}, extend it to low-skill conversion failures in Sec.~\ref{subsec:two_regime}, and compare the structural properties of the two resulting models in Sec.~\ref{subsec:rk_vs_davidson}.

\subsection{Paired-comparison formulations and boundary conditions}
\label{subsec:base_theory}

Let $r_i, r_j \in \mathbb{R}$ denote the latent ratings of players $i$ and $j$ expressed in natural logit units, and let $\Delta r = r_i - r_j$ and $\bar{r} = (r_i + r_j)/2$ denote their rating difference and arithmetic mean, respectively. We consider two distinct generalizations of the Bradley--Terry model for discrete ternary outcomes $O_{ij} \in \{1, 0.5, 0\}$, denoting the symmetric skill-dependent draw propensity by $d(r_i, r_j)$ in both frameworks.

First, following \citet{RaoKupper1967}, the cumulative-link ordinal logistic formulation treats $d(r_i, r_j) > 0$ as a rating-dependent draw threshold:

\begin{equation}
P_{\mathrm{RK}}(O_{ij})  = 
\begin{cases} 
\sigma\big(\Delta r - d(r_i, r_j)\big) & \mbox{if } O_{ij}=1,\\
\sigma\big(\Delta r + d(r_i, r_j)\big) - \sigma\big(\Delta r - d(r_i, r_j)\big) & \mbox{if } O_{ij}=0.5,\\
1 - \sigma\big(\Delta r + d(r_i, r_j)\big) & \mbox{if } O_{ij}=0,
\end{cases}
\label{eq:probs_rk}
\end{equation}
Because $\sigma(x) = (1 + e^{-x})^{-1}$ is strictly increasing, Eq.~\eqref{eq:probs_rk} defines a valid probability simplex whenever $d(r_i, r_j) > 0$.

Second, following \citet{Davidson1970}, the multinomial geometric-mean formulation sets the tie weight proportional to $\sqrt{e^{r_i} e^{r_j}} = e^{\bar{r}}$, treating $d(r_i, r_j) \in \mathbb{R}$ as a symmetric log-tie propensity\footnote{Corresponding to tie multiplier $\nu(r_i, r_j) = e^{d(r_i, r_j)} > 0$}:
\begin{equation}
P_{\mathrm{D}}(O_{ij}) = \frac{1}{Z_{ij}}
\begin{cases} 
e^{r_i}  & \mbox{if } O_{ij}=1,\\
e^{\bar{r} + d(r_i, r_j)}   & \mbox{if } O_{ij}=0.5,\\
e^{r_j} & \mbox{if } O_{ij}=0,
\end{cases}
\label{eq:probs_d}
\end{equation}
where $Z_{ij} = e^{r_i} + e^{r_j} + e^{\bar{r} + d(r_i, r_j)}$ is the partition function. Unlike Eq.~\eqref{eq:probs_rk}, Eq.~\eqref{eq:probs_d} defines a strictly positive probability simplex for any unconstrained real-valued function $d(r_i, r_j) \in \mathbb{R}$, with negative values $d(r_i, r_j) < 0$ simply corresponding to equal-rating draw probabilities below $1/3$. Note that white's first-move advantage can be incorporated directly into either Eq.~\eqref{eq:probs_rk} or Eq.~\eqref{eq:probs_d} by replacing $\Delta r$ with $\Delta r + w$, where player $i$ plays white and $w > 0$ quantifies white's advantage. In the following, we neglect this color offset to keep the structural analysis transparent.

Along the equal-rating slice $r_i = r_j = r$ ($\Delta r = 0$), the draw probabilities in Eqs.~\eqref{eq:probs_rk} and \eqref{eq:probs_d} simplify respectively to
\begin{equation}
\label{eq:prob_draw_equal_rating}
\begin{split}
&P_{\mathrm{RK}}(O_{ij} = 0.5 \mid r, r) = \tanh\!\left(\frac{d(r, r)}{2}\right), \\
&P_{\mathrm{D}}(O_{ij} = 0.5 \mid r, r) = \frac{e^{d(r, r)}}{2 + e^{d(r, r)}} = \sigma\big(d(r, r) - \ln 2\big).
\end{split}
\end{equation}
Importantly, in the high-draw regime ($d \gg 1$), the probability of a decisive outcome exhibits the exact same leading-order exponential tail in both frameworks:
\begin{equation}
\label{eq:shared_tail}
1 - \tanh\!\left(\frac{d}{2}\right) = \frac{2}{e^d + 1} \approx 2e^{-d}, \qquad
1 - \frac{e^{d}}{2 + e^{d}} = \frac{2}{e^{d} + 2} \approx 2e^{-d}.
\end{equation}
More generally, holding $d$ fixed for unequal ratings ($\Delta r \neq 0$), both models reproduce the familiar empirical decay of draw frequency with increasing skill mismatch: $P(O_{ij} = 0.5)$ is symmetric in $\Delta r$, has its maximum at $\Delta r = 0$, and decreases monotonically toward zero as $|\Delta r|$ grows.

Assuming that the game under optimal play is a draw, any valid symmetric draw-propensity function $d(r_i, r_j)$ (whether acting as the cumulative threshold in Rao--Kupper or the log-tie propensity in Davidson) must satisfy three asymptotic boundary conditions:

\begin{enumerate}[label=(\roman*)]
\item \emph{Asymptotic Optimal Draw:} As two equally skilled players approach optimal play ($r_i = r_j = r \to +\infty$), the game converges to a draw with certainty, i.e.\
\begin{equation}
    \lim_{r \to +\infty} P(O_{ij} = 0.5 \mid r, r) = 1, 
\end{equation}
which in both models implies
\begin{equation}
\label{eq:axiom1}
\lim_{r \to +\infty} d(r, r) = +\infty.
\end{equation}

\item \emph{Dominance Under Extreme Skill Mismatch:} If player $i$ approaches optimal play ($r_i \to +\infty$) against an opponent of fixed finite skill $r_j$, player $i$ wins with certainty, i.e.\
\begin{equation}
   \lim_{r_i \to +\infty} P(O_{ij} = 1) = 1. 
\end{equation} 
Inspecting Eqs.~\eqref{eq:probs_rk} and \eqref{eq:probs_d} shows that this requires
\begin{equation}
\label{eq:axiom2}
\begin{split}
&\lim_{r_i \to +\infty} \big(r_i - d(r_i, r_j)\big) = +\infty \;\; \text{(Rao--Kupper)}, \\
&\lim_{r_i \to +\infty} \left(\frac{r_i}{2} - d(r_i, r_j)\right) = +\infty \;\; \text{(Davidson)}.
\end{split}
\end{equation}

\item \emph{Non-Degeneracy at Low Skill:} As player ratings decrease ($r_i, r_j \to -\infty$), draw probabilities must remain strictly positive and well-defined. This implies that, in Rao--Kupper, $d(r_i, r_j)$ must remain strictly positive and bounded away from zero, while in Davidson, $d(r_i, r_j)$ must remain bounded from below so that $e^{d(r_i, r_j)}$ does not vanish.
\end{enumerate}

Notice that a naive linear function of the arithmetic mean, i.e.\ $d_0 + \alpha \bar{r}$, violates condition (ii) whenever $\alpha \ge 2$ in the Rao--Kupper model and whenever $\alpha \ge 1$ in the Davidson model, erroneously predicting that an arbitrarily strong engine playing a fixed amateur would fail to win with certainty.

\subsection{Quantal response equilibrium derivation}
\label{subsec:qre}

Since Eqs.~\eqref{eq:probs_rk} and \eqref{eq:probs_d} share the identical high-precision decisive-game tail in Eq.~\eqref{eq:shared_tail}, we can derive a unified game-theoretic functional form for $d(r_i, r_j)$ across both paired-comparison families directly from behavioral game theory.

Let us model move selection via a logit quantal response equilibrium (QRE) \citep{McKelveyPalfrey1995}. In a position with game-theoretic value $V = 0.5$, suppose optimal drawing moves yield expected payoff $V = 0.5$ while decisive blunders yield $V = 0$. A player with QRE precision parameter $\lambda_i \ge 0$ in a given position $s$ selects a specific move $m$ with probability
\begin{equation}
p(m \mid s) = \frac{e^{\lambda_i V(m)}}{\sum_{m'} e^{\lambda_i V(m')}},
\end{equation}
where the sum in the denominator runs over all legal moves $m'$ available at position $s$. Hence, the probability that player $i$ commits a game-losing blunder on a given move can be expressed as
\begin{equation}
\epsilon(\lambda_i) \approx c \, e^{-\lambda_i \Delta V},
\end{equation}
where $c > 0$ reflects the local ratio of losing moves to drawing moves, and $\Delta V = 0.5$ is the difference in value between an optimal drawing move and a decisive blunder.

Over a match of $L$ critical moves per side, a draw occurs when neither player blunders. Hence, we can express the draw probability as
\begin{equation}
P(\text{draw}) \approx \big(1 - \epsilon(\lambda_i)\big)^L \big(1 - \epsilon(\lambda_j)\big)^L 
\approx \exp\!\Big(-L c \big(e^{-\lambda_i \Delta V} + e^{-\lambda_j \Delta V}\big)\Big).
\label{eq:qre_gumbel}
\end{equation}
In the high-precision regime, i.e.\ $\lambda_i, \lambda_j \gg 1$, the decisive-game probability is $1 - P(\text{draw}) \approx L c \big(e^{-\lambda_i \Delta V} + e^{-\lambda_j \Delta V}\big)$. Matching this expression with the shared asymptotic decisive tail $2e^{-d}$ from Eq.~\eqref{eq:shared_tail} and identifying QRE log-precision linearly with rating ($\lambda \Delta V = \alpha r$), we obtain
\begin{equation}
2e^{-d} = L c \left(e^{-\alpha r_i} + e^{-\alpha r_j}\right).
\end{equation}
Solving for $d$ yields the high-precision draw-propensity function for both paired-comparison families:
\begin{equation}
d_{\mathrm{high}}(r_i, r_j) = d_0 - \ln\!\left(\frac{e^{-\alpha r_i} + e^{-\alpha r_j}}{2}\right),
\label{eq:psi_qre}
\end{equation}
where $d_0 = -\ln(Lc/2)$. Eq.~\eqref{eq:psi_qre} is a smooth soft-minimum of $\alpha r_i$ and $\alpha r_j$, formalizing the intuition that a draw requires both players to avoid decisive errors. Because 
\begin{equation}
    \lim_{r_i \to +\infty} d_{\mathrm{high}}(r_i, r_j) = d_0 + \ln 2 + \alpha r_j < \infty,
\end{equation}
any $\alpha > 0$ satisfies both high-skill boundary conditions (i) and (ii) in Eqs.~\eqref{eq:axiom1}--\eqref{eq:axiom2} across both models.

The two paired-comparison families differ only in the theoretical upper bound placed on the slope $\alpha$ under idealized single-blunder QRE dynamics, where the first-blunder win-to-loss ratio equals $\frac{\epsilon(\lambda_j)}{\epsilon(\lambda_i)} = e^{\alpha(r_i - r_j)}$. In the Rao--Kupper model, taking the asymptotic high-$d$ limit ($d \gg |\Delta r|$) gives the win-to-loss odds ratio
\begin{equation}
\frac{P_{\mathrm{RK}}(O_{ij} = 1)}{P_{\mathrm{RK}}(O_{ij} = 0)} \approx \frac{e^{\Delta r - d}}{e^{-(\Delta r + d)}} = e^{2\Delta r},
\end{equation}
yielding an upper bound of $\alpha = 2$. In the Davidson model, by contrast, the win-to-loss odds ratio satisfies
\begin{equation}
\frac{P_{\mathrm{D}}(O_{ij} = 1)}{P_{\mathrm{D}}(O_{ij} = 0)} = e^{\Delta r}
\end{equation}
identically for all $d(r_i, r_j)$, yielding an upper bound of $\alpha = 1$. In practice, imperfect conversion of opponent errors and finite-clock time pressure should attenuate $\alpha$ into the intervals $\alpha \in (0, 2)$ for Rao--Kupper and $\alpha \in (0, 1)$ for Davidson.

\subsection{Two-regime extension for low-skill conversion failure}
\label{subsec:two_regime}

The high-skill propensity in Eq.~\eqref{eq:psi_qre} rests on the assumption that any losing blunder by one player is reliably converted into a victory by the opponent. At very low ratings, however, players frequently fail to execute elementary checkmating patterns or manage pawn endgames, resulting in draws via accidental stalemate, threefold repetition, insufficient mating material, or the $50$-move rule. Indeed, under uniformly random legal move selection ($\lambda = 0$), chess games terminate in draws roughly $85\%$ of the time, mostly due to mutual material depletion and the $50$-move rule \citep{Labelle2016}.

To capture this second regime analytically, we model each player's capacity to convert a winning advantage as growing exponentially with rating, $C(r) = e^{\eta r}$, where $\eta > 0$ measures the rate at which players acquire basic endgame technique. Notice the structural duality between the two regimes:

\begin{itemize}
\item\emph{High-skill blunder avoidance (soft-minimum):} Avoiding a decisive game requires both players to avoid blundering. Total match error propensity is therefore proportional to the sum of individual error rates, $\frac{1}{2}(e^{-\alpha r_i} + e^{-\alpha r_j})$, which is dominated by the weaker player.

\item\emph{Low-skill conversion capacity (soft-maximum):} Avoiding a conversion-failure draw requires only that at least one player possesses sufficient technique to force checkmate when ahead. Total match conversion capacity is therefore governed by the arithmetic mean of individual capacities,
\begin{equation}
C_{\mathrm{conv}}(r_i, r_j) = \frac{e^{\eta r_i} + e^{\eta r_j}}{2},
\end{equation}
which is dominated by the stronger player.
\end{itemize}

To link conversion capacity to draw propensity from first principles, we observe that a decisive outcome requires two sequential events: a decisive blunder must occur with probability $P_{\mathrm{blunder}}$, and the advantaged player must successfully convert that advantage into a win with conditional probability $P_{\mathrm{convert}}$, yielding $1 - P(\text{draw}) = P_{\mathrm{blunder}} \cdot P_{\mathrm{convert}}$. Modeling endgame conversion via a Luce choice ratio between match conversion capacity $C_{\mathrm{conv}}(r_i, r_j)$ and unit baseline endgame resistance gives
\begin{equation}
P_{\mathrm{convert}} = \frac{C_{\mathrm{conv}}(r_i, r_j)}{1 + C_{\mathrm{conv}}(r_i, r_j)} = \frac{1}{1 + C_{\mathrm{conv}}(r_i, r_j)^{-1}}.
\end{equation}
Substituting $P_{\mathrm{blunder}} \approx L c (e^{-\alpha r_i} + e^{-\alpha r_j})$ and $P_{\mathrm{convert}}$ into the shared leading-order tail relation $1 - P(\text{draw}) \approx 2e^{-d}$ and taking negative logarithms yields the additive two-regime draw propensity:
\begin{equation}
d(r_i, r_j) = d_0 - \ln\!\left(\frac{e^{-\alpha r_i} + e^{-\alpha r_j}}{2}\right) + \ln\!\left(1 + \frac{2}{e^{\eta r_i} + e^{\eta r_j}}\right).
\label{eq:psi_full}
\end{equation}
Embedding Eq.~\eqref{eq:psi_full} into Eq.~\eqref{eq:probs_rk} defines the \emph{QRE--Rao--Kupper} rating model, while embedding it into Eq.~\eqref{eq:probs_d} defines the \emph{QRE--Davidson} rating model\footnote{Note that while both models share the identical functional form for $d(r_i, r_j)$ and identical high-draw asymptotics, the calibrated parameter values $(d_0, \alpha, \eta)$ at low-to-moderate draw rates are specific to each link function.}. Importantly, because $C_{\mathrm{conv}}(r_i, r_j)$ acts as a soft-maximum, if a highly skilled player ($r_i \to +\infty$) faces a novice ($r_j$ finite), $C_{\mathrm{conv}}(r_i, r_j) \to +\infty$ and the conversion-failure term vanishes, preserving boundary condition (ii) in Eq.~\eqref{eq:axiom2} for both models without predicting accidental draws in heavily mismatched games.

Along the equal-rating diagonal $r_i = r_j = r$, Eq.~\eqref{eq:psi_full} reduces to
\begin{equation}
\label{eq:diagonal}
d(r, r) = d_0 + \alpha r + \ln(1 + e^{-\eta r}),
\end{equation}
and in the low-skill limit ($r \to -\infty$), we have
\begin{equation}
d(r, r) \approx d_0 - (\eta - \alpha)r.
\end{equation}
Hence, for draw propensity to increase as player skill decreases toward random play, we require $\eta > \alpha > 0$. Intuitively, this inequality reflects the hierarchy of chess skills: mastering elementary checkmating patterns requires substantially less search precision than playing an entire multi-phase game without a single tactical blunder. Consequently, conversion failures decay faster with rating ($\eta$) than full-game tactical blunders ($\alpha$), producing a distinct draw minimum at intermediate skill.

For any $\eta > \alpha > 0$, $d(r, r)$ in Eq.~\eqref{eq:diagonal} is strictly convex and attains a unique global minimum at
\begin{equation}
\begin{split}
&r^* = \frac{1}{\eta}\ln\!\left(\frac{\eta}{\alpha} - 1\right),\\ 
&d_{\min} = d(r^*, r^*) = d_0 + \frac{\alpha}{\eta}\ln\!\left(\frac{\eta}{\alpha} - 1\right) + \ln\!\left(\frac{\eta}{\eta - \alpha}\right).
\end{split}
\label{eq:psi_min}
\end{equation}
In the QRE--Davidson model, any $d_{\min} \in \mathbb{R}$ satisfies all three boundary conditions in Sec.~\ref{subsec:base_theory} automatically, while in the QRE--Rao--Kupper model, all three boundary conditions hold provided $d_{\min} > 0$.

\subsection{Structural comparison of the two models}
\label{subsec:rk_vs_davidson}

Although both models share the exact same draw-propensity function $d(r_i, r_j)$ and identical high-draw behavior, their underlying probability links behave quite differently when draw rates are low or when players are unevenly matched. Four practical differences stand out:

\paragraph{1. Decisive games.}
Suppose we restrict attention solely to games that end in a win or a loss ($O_{ij} \neq 0.5$). In QRE--Davidson, the conditional probability that player $i$ wins is simply
\begin{equation}
P_{\mathrm{D}}(O_{ij} = 1 \mid O_{ij} \neq 0.5) = \sigma(\Delta r),
\end{equation}
which depends only on the skill difference $\Delta r$ and is completely independent of the draw propensity $d(r_i, r_j)$. Intuitively, if a decisive game is triggered by the first fatal blunder, who blunders first depends strictly on the relative error rates of the two players. In QRE--Rao--Kupper, by contrast, the draw threshold alters the decisive odds: the conditional win probability shifts from $\sigma(\Delta r)$ when $d \to 0$ to $\sigma(2\Delta r)$ when $d \to \infty$, effectively doubling the decisive log-odds slope in draw-heavy regimes.

\paragraph{2. Relative probabilities of draws and weaker-player wins under large skill mismatches.}
Consider a strong player facing a much weaker opponent ($\Delta r \gg 1$ with $r_j$ fixed). In real chess, holding a much stronger opponent to a draw is difficult, but winning the game is even harder. QRE--Davidson captures this hierarchy naturally: as $\Delta r$ increases, the draw probability decays as $e^{-\Delta r / 2}$ whereas the probability of a win by the lower-rated player ($O_{ij} = 0$) decays faster as $e^{-\Delta r}$. Their ratio,
\begin{equation}
\frac{P_{\mathrm{D}}(O_{ij} = 0.5)}{P_{\mathrm{D}}(O_{ij} = 0)} = e^{d(r_i, r_j)} e^{\Delta r / 2},
\end{equation}
grows exponentially with the skill gap, ensuring that draws become increasingly likely relative to wins by the weaker player as mismatches widen. In QRE--Rao--Kupper, both the draw probability and the weaker-player win probability decay at the exact same exponential rate $e^{-\Delta r}$, locking their limiting ratio to a constant:
\begin{equation}
\lim_{r_i \to +\infty} \frac{P_{\mathrm{RK}}(O_{ij} = 0.5)}{P_{\mathrm{RK}}(O_{ij} = 0)} = e^{2 d_{\infty}(r_j)} - 1,
\end{equation}
where $d_{\infty}(r_j) = \lim_{r_i \to +\infty} d(r_i, r_j) = d_0 + \ln 2 + \alpha r_j$. Whenever $d_{\infty}(r_j) < \frac{1}{2}\ln 2 \approx 0.347$ (corresponding to equal-rating draw rates below $\approx 17\%$), Rao--Kupper makes the unrealistic prediction that a heavily outmatched opponent is more likely to defeat a grandmaster than to secure a draw.

\paragraph{3. Positivity constraints and equal-rating curvature.}
Because in the Davidson model $d(r_i, r_j)$ enters through the exponential weight $e^{d(r_i, r_j)}$, it yields valid probabilities for any real value $d \in (-\infty, +\infty)$. Moreover, its equal-rating draw curve $\sigma(d - \ln 2)$ is S-shaped (convex below $0.5$ and concave above $0.5$), matching the S-shaped geometry of the unapproximated QRE survival curve $P_{\mathrm{QRE}}(r) = \exp(-2Lc e^{-\alpha r})$ in Eq.~\eqref{eq:qre_gumbel}. By contrast, Rao--Kupper's equal-rating curve $\tanh(d/2)$ is strictly concave for all $d > 0$ and requires $d(r_i, r_j) > 0$ across every possible pairing. While requiring $d_{\min} > 0$ suffices along the equal-rating diagonal, in extreme mismatches between a strong player ($r_i \gg 0$) and a beginner ($r_j \ll 0$), the raw formula in Eq.~\eqref{eq:psi_full} approaches $d_0 + \ln 2 + \alpha r_j$, which eventually turns negative for sufficiently low $r_j$ unless $d$ is passed through a positivity-preserving transformation (such as the softplus mapping introduced in Sec.~\ref{subsec:unconstrained_benchmark}).

\paragraph{4. Latent-performance interpretation and Elo continuity.}
An appealing conceptual feature of the QRE--Rao--Kupper model is its direct interpretation as a latent performance-margin model. Because Eq.~\eqref{eq:probs_rk} represents the probability that two noisy single-game performances $Y_i$ and $Y_j$ fall within a draw margin $|Y_i - Y_j| \le d(r_i, r_j)$, replacing the logistic distribution with a Gaussian distribution yields a direct skill-dependent generalization of TrueSkill \citep{HerbrichEtAl2006}. Moreover, letting $p_0 = P(O_{ij} = 0.5 \mid r, r)$ denote the equal-rating draw probability, the slope of the expected score $E(O_{ij})$ at $\Delta r = 0$ is $\frac{1 - p_0^2}{4}$ in Rao--Kupper compared to $\frac{1 - p_0}{4}$ in Davidson. For moderate draw rates (e.g.\ $p_0 = 0.10$), Rao--Kupper reduces the classical Elo slope ($1/4$) by only $1\%$ rather than $10\%$, keeping expected scores slightly closer to traditional Elo scaling.

\section{Online rating update dynamics}
\label{sec:updates}

Given either QRE--Rao--Kupper (Eqs.~\eqref{eq:probs_rk} and \eqref{eq:psi_full}) or QRE--Davidson (Eqs.~\eqref{eq:probs_d} and \eqref{eq:psi_full}), we can update player ratings online after each observed outcome $O_{ij} \in \{1, 0.5, 0\}$ via a single step of stochastic gradient ascent on the single-game log-likelihood $\mathcal{L}(r_i, r_j) = \ln P(O_{ij} \mid r_i, r_j)$ with step-size parameter $K > 0$:
\begin{equation}
r_i \leftarrow r_i + K \frac{\partial \mathcal{L}}{\partial r_i}, \qquad r_j \leftarrow r_j + K \frac{\partial \mathcal{L}}{\partial r_j}.
\end{equation}

Let $d_i \equiv \frac{\partial d(r_i, r_j)}{\partial r_i}$ and $d_j \equiv \frac{\partial d(r_i, r_j)}{\partial r_j}$ denote the partial derivatives of the two-regime draw propensity in Eq.~\eqref{eq:psi_full}. Differentiating Eq.~\eqref{eq:psi_full} yields the shared closed-form propensity gradient:
\begin{equation}
d_i = \alpha \frac{e^{-\alpha r_i}}{e^{-\alpha r_i} + e^{-\alpha r_j}} - \eta \left(\frac{2}{2 + e^{\eta r_i} + e^{\eta r_j}}\right) \frac{e^{\eta r_i}}{e^{\eta r_i} + e^{\eta r_j}},
\label{eq:psi_grad}
\end{equation}
with $d_j$ obtained analogously by swapping indices $i$ and $j$.

In the \emph{QRE--Rao--Kupper} model, defining $z_{\pm} = \Delta r \pm d(r_i, r_j)$ and $p_{\pm} = \sigma(z_{\pm})$ and applying the chain rule to Eq.~\eqref{eq:probs_rk} yields the piecewise gradient updates for player $i$,
\begin{equation}
\label{eq:update_rk_i}
\frac{\Delta r_i^{\mathrm{RK}}}{K} =
\begin{cases}
(1 - p_-)(1 - d_i), & \mbox{if } O_{ij}=1,\\
(1 - p_+ - p_-) + d_i \,\Phi(z_+, z_-), & \mbox{if } O_{ij}=0.5,\\
-p_+(1 + d_i), & \mbox{if } O_{ij}=0,
\end{cases}
\end{equation}
and for player $j$,
\begin{equation}
\label{eq:update_rk_j}
\frac{\Delta r_j^{\mathrm{RK}}}{K} =
\begin{cases}
-(1 - p_-)(1 + d_j), & \mbox{if } O_{ij}=1,\\
-(1 - p_+ - p_-) + d_j \,\Phi(z_+, z_-), & \mbox{if } O_{ij}=0.5,\\
p_+(1 - d_j), & \mbox{if } O_{ij}=0,
\end{cases}
\end{equation}
where the draw-propensity factor $\Phi(z_+, z_-)$ is strictly positive:
\begin{equation}
\Phi(z_+, z_-) = \frac{p_+(1 - p_+) + p_-(1 - p_-)}{p_+ - p_-} > 0.
\end{equation}

In the \emph{QRE--Davidson} model, differentiating the log-partition function yields
\begin{equation}
\frac{\partial \ln Z_{ij}}{\partial r_i} = E_{\mathrm{D}}(O_{ij}) + d_i P_{\mathrm{D}}(O_{ij} = 0.5),
\end{equation}
where 
\begin{equation}
    E_{\mathrm{D}}(O_{ij}) = P_{\mathrm{D}}(O_{ij} = 1) + \frac{1}{2} P_{\mathrm{D}}(O_{ij} = 0.5)
\end{equation}
is player $i$'s expected score. Across all three outcomes $O_{ij} \in \{1, 0.5, 0\}$, the three branches collapse into a single unified update rule:
\begin{equation}
\label{eq:update_d}
\begin{split}
\frac{\Delta r_i^{\mathrm{D}}}{K} &= \big(O_{ij} - E_{\mathrm{D}}(O_{ij})\big) + d_i \big(\mathbb{I}(O_{ij} = 0.5) - P_{\mathrm{D}}(O_{ij} = 0.5)\big), \\
\frac{\Delta r_j^{\mathrm{D}}}{K} &= -\big(O_{ij} - E_{\mathrm{D}}(O_{ij})\big) + d_j \big(\mathbb{I}(O_{ij} = 0.5) - P_{\mathrm{D}}(O_{ij} = 0.5)\big),
\end{split}
\end{equation}
where $\mathbb{I}(\cdot)$ denotes the indicator function.

\subsection{Behavioral interpretation of draw updates}

In both models, the rating update following a draw ($O_{ij} = 0.5$) decomposes cleanly into two interpretable components. The first term, given by $(1 - p_+ - p_-) = 2(0.5 - E_{\mathrm{RK}}(O_{ij}))$ in Eq.~\eqref{eq:update_rk_i} and by $(0.5 - E_{\mathrm{D}}(O_{ij}))$ in Eq.~\eqref{eq:update_d}, represents the zero-sum skill correction. Whenever $r_i \neq r_j$, this term rewards the lower-rated player for holding a draw and penalizes the higher-rated favorite. The second term, given by $d_i \Phi(z_+, z_-)$ in Rao--Kupper and by $d_i (1 - P_{\mathrm{D}}(O_{ij} = 0.5))$ in Davidson, represents the non-zero-sum, regime-dependent draw adjustment. Because both $\Phi(z_+, z_-)$ and $(1 - P_{\mathrm{D}}(O_{ij} = 0.5))$ are strictly positive, the sign of this adjustment is governed entirely by $d_i$ in Eq.~\eqref{eq:psi_grad}. Above the critical rating $r^*$, $d_i$ is positive for equally rated players, so a draw slightly increases both ratings, reflecting statistical evidence of low-blunder play. Conversely, below $r^*$, $d_i$ becomes negative, so a draw between novices slightly decreases both ratings, penalizing mutual conversion failure. Moreover, Eq.~\eqref{eq:update_d} makes transparent that decisive games carry the complementary draw-surprise adjustment $-d_i P_{\mathrm{D}}(O_{ij} = 0.5)$, slightly moderating rating changes when an unexpectedly decisive game occurs in a draw-heavy elite pairing.

\subsection{Scale anchoring and resistance to rating drift}

Neither the ratings updates in Eqs.~\eqref{eq:update_rk_i}--\eqref{eq:update_rk_j} nor those in Eq.~\eqref{eq:update_d} are zero-sum, i.e.\ $\Delta r_i + \Delta r_j \neq 0$. A notable structural consequence of these non-zero-sum dynamics is the breaking of translation (shift) invariance. In classical Elo-type systems, outcome expectations depend exclusively on rating differences $r_i - r_j$, rendering the model invariant under any global shift $r_k \mapsto r_k + C$. Consequently, standard rating scales require an arbitrary initialization anchor and cannot distinguish a population whose true playing strength is rising from one that is stagnant.

In both of our game-theoretic formulations, once the structural parameters $(d_0, \alpha, \eta)$ are calibrated, shifting all ratings by a constant changes the predicted draw frequencies and violates the empirical mapping between rating and draw propensity. Each player's rating $r_i$ therefore acquires an intrinsic physical interpretation anchored to their equal-opponent draw rate in Eq.~\eqref{eq:prob_draw_equal_rating} and their position relative to the universal draw minimum $r^*$.

Within a stationary competitive environment, this coupling provides natural resistance to artificial rating inflation and deflation. If the overall player pool genuinely improves over time (for instance, due to wider access to training tools), blunder rates decline and equal-rating draw frequencies rise. The positive draw-propensity adjustments ($d_i > 0$ above $r^*$) then shift the population rating distribution upward to reflect true skill gains rather than masking them behind a fixed mean. Conversely, when large cohorts of beginners enter a rating pool, their elevated conversion-failure rates ($d_i < 0$ below $r^*$) anchor their ratings in the low-skill regime without artificially deflating the ratings of established players.

Importantly, this scale-anchoring mechanism is not confounded by the skill dispersion of the player pool. In live competitions, aggregate draw frequencies depend not only on absolute playing strength, but also on matchmaking variance: a tightly clustered pool ($|r_i - r_j| \approx 0$) exhibits a higher overall draw rate than a widely dispersed pool with frequent skill mismatches, even at the same mean rating. Because Eqs.~\eqref{eq:update_rk_i}--\eqref{eq:update_rk_j} and Eq.~\eqref{eq:update_d} are exact stochastic gradients of their respective single-game conditional log-likelihoods, the expected rating update evaluated at the true ratings vanishes identically for every pairing $(r_i, r_j)$, irrespective of the rating gap $|r_i - r_j|$. When a widely dispersed pool produces fewer overall draws due to wider rating differences, Eqs.~\eqref{eq:probs_rk} and \eqref{eq:probs_d} already anticipate reduced draw probabilities for those mismatched pairings, leaving the equilibrium rating anchor unaffected by fluctuations in pool dispersion.

\subsection{Asymptotic reduction to log-linear Davidson models}
\label{subsec:glickman_comparison}

Extending our derivation to the Davidson framework reveals an exact analytical link between behavioral game theory and the strength-dependent paired-comparison models recently proposed by \citet{Glickman2025a, Glickman2025b}. Neglecting color effects to match Eq.~\eqref{eq:probs_d}, \citet{Glickman2025a} specifies multinomial Davidson probabilities of the form
\begin{equation}
\label{eq:glickman_probs}
P(O_{ij}) = \frac{1}{Z_{ij}}
\begin{cases}
e^{r_i}, & \mbox{if } O_{ij}=1,\\
e^{\beta_0 + (1 + \beta_1)\bar{r}}, & \mbox{if } O_{ij}=0.5,\\
e^{r_j}, & \mbox{if } O_{ij}=0,
\end{cases}
\end{equation}
which corresponds precisely to Eq.~\eqref{eq:probs_d} with a log-linear mean tie propensity $d_{\mathrm{lin}}(r_i, r_j) = \beta_0 + \beta_1 \bar{r}$.

To see how Eq.~\eqref{eq:glickman_probs} emerges from our QRE--Davidson model, let us write $r_i = \bar{r} + \Delta r / 2$ and $r_j = \bar{r} - \Delta r / 2$. Using the hyperbolic identities $\frac{1}{2}(e^{-\alpha r_i} + e^{-\alpha r_j}) = e^{-\alpha \bar{r}}\cosh(\alpha \Delta r / 2)$ and $\frac{1}{2}(e^{\eta r_i} + e^{\eta r_j}) = e^{\eta \bar{r}}\cosh(\eta \Delta r / 2)$, the two-regime log-tie propensity $d(r_i, r_j)$ in Eq.~\eqref{eq:psi_full} admits the exact decomposition
\begin{equation}
\label{eq:glickman_decomp}
d(r_i, r_j) = \underbrace{d_0 + \alpha \bar{r}}_{\text{Log-linear mean}} - \underbrace{\ln\cosh\!\left(\frac{\alpha \Delta r}{2}\right)}_{\text{Mismatch blunder penalty}} + \underbrace{\ln\!\left(1 + \frac{e^{-\eta \bar{r}}}{\cosh(\eta \Delta r / 2)}\right)}_{\text{Conversion-failure correction}}.
\end{equation}
Eq.~\eqref{eq:glickman_decomp} shows that Glickman's phenomenological specification ($\beta_0 = d_0$, $\beta_1 = \alpha$) is the exact asymptotic limit of QRE--Davidson under two joint conditions: (i) \emph{reliable endgame conversion} ($\eta \bar{r} \gg 1$), under which the third term decays exponentially as $O(e^{-\eta \bar{r}})$, and (ii) \emph{tightly matched pairings} ($|\alpha \Delta r| \ll 1$), under which $\ln\cosh(\alpha \Delta r / 2) = \frac{1}{8}\alpha^2 (\Delta r)^2 + O(\Delta r^4) \approx 0$. Because \citet{Glickman2025a, Glickman2025b} calibrated Eq.~\eqref{eq:glickman_probs} primarily on top over-the-board tournaments and correspondence player pools (where players sit well above $r^*$ and pairings are relatively close) both approximations are well satisfied in that domain.

Across wider skill distributions and unrestricted matchmaking pools, however, retaining the full two-regime structure in Eq.~\eqref{eq:glickman_decomp} resolves two structural limitations of the log-linear approximation. First, under extreme skill mismatches ($r_i \to +\infty$ at fixed $r_j$), dropping the mismatch blunder penalty causes the draw weight in Eq.~\eqref{eq:glickman_probs} to grow as $e^{\frac{1 + \beta_1}{2}r_i}$, violating mismatch dominance (boundary condition (ii)) whenever $\beta_1 \ge 1$. Retaining the term cancels the divergent $\frac{1}{2}\alpha r_i$ growth and ensures $\lim_{r_i \to +\infty} d(r_i, r_j) = d_0 + \ln 2 + \alpha r_j < \infty$, preserving win dominance for all $\eta > \alpha > 0$ (while single-blunder QRE dynamics independently bound the intrinsic slope to $\alpha \le 1$). Second, in the low-skill regime ($r \to -\infty$), $d_{\mathrm{lin}}(r, r) = \beta_0 + \beta_1 r$ drives equal-rating draw probabilities monotonically to zero when $\beta_1 > 0$, causing equal-rating draws to shift both players' ratings upward at every skill tier. Retaining the conversion-failure term in Eq.~\eqref{eq:glickman_decomp} restores the full U-shaped draw profile and reverses the sign of draw updates below $r^*$, preventing beginner conversion failures from artificially inflating novice ratings. At the same time, \citet{Glickman2025a, Glickman2025b} incorporates strength-dependent color effects and a dynamic Bayesian state-space filter for time-varying rating uncertainty, making a synthesis of our QRE--Davidson likelihood with dynamic Bayesian filtering a natural direction for future work.

\section{Empirical validation on online chess games}
\label{sec:empirical}

To test whether real competitive play exhibits the two-regime draw dynamics predicted by our game-theoretic framework, we analyze a large corpus of rated chess games played on Lichess.org. Lichess is a free, open-source online chess platform hosting nearly $100$ million rated games per month, with over $9$ billion cumulative games publicly archived in its monthly open database \citep{LichessDatabase}.

Across each time-control category (such as Rapid or Blitz), Lichess tracks player strength using the Glicko-2 rating system, which is a dynamic Bayesian extension of Glicko \citep{Glickman1999} that maintains a point rating $R$, a rating deviation measuring current uncertainty, and a volatility parameter. Every newly registered account is initialized at the platform's nominal anchor of $R_0 = 1500$. To map observed platform ratings $R_k$ (expressed on the traditional $400$-point logistic scale) onto the latent natural-logit coordinates of Sec.~\ref{sec:theory}, we center ratings at this $1500$-point initialization anchor and define standardized platform logits as
\begin{equation}
\label{eq:lichess_logit_map}
x_k = \frac{\ln 10}{400}\big(R_k - 1500\big).
\end{equation}
Centering at $1500$ places the reference origin $x_k = 0$ near the middle of the active human rating distribution. Along the equal-rating diagonal ($R_W \approx R_B$, so $x_W - x_B \approx 0$), any global scale factor between dynamic Glicko-2 ratings and static paired-comparison logits is absorbed directly into the effective slopes $(\alpha, \eta)$ in Eq.~\eqref{eq:diagonal}, allowing us to set $r_k = x_k$ without loss of generality. Across unconstrained pairings ($R_W \neq R_B$), by contrast, decisive win-versus-loss frequencies separately identify the latent rating scale, which we capture via a model-specific multiplier $r_k = \gamma x_k$ ($\gamma > 0$).

Before turning to the data, it is also important to note that online chess is predominantly played under faster time controls than classical over-the-board tournaments. Because Eq.~\eqref{eq:psi_full} models move selection and endgame conversion without an explicit clock-depletion variable, the theoretical U-shaped draw profile characterizes play under ample thinking time. Under tight zero-increment clocks, time acts as an exogenous upper bound on game duration that converts protracted games into decisive time forfeits, reducing overall draw rates and truncating the two skill regimes asymmetrically. In particular, low-skill conversion-failure draws (such as drifting into the $50$-move rule, mutual material depletion, or accidental late-game stalemates) typically unfold over long games. Under very fast clocks, novices frequently exhaust their time while opposing mating material remains on the board, converting potential draws into losses on time. Consequently, while a pronounced U-shaped draw profile should emerge in slower formats, progressively tighter clocks should attenuate both tails and flatten the low-skill left branch most strongly.

We organize our empirical evaluation in two complementary stages. First, in Sec.~\ref{subsec:equal_rating_fit}, we isolate stratified equal-rating pairings across Rapid and Blitz formats to test the diagonal U-shaped draw trajectory and its deformation under increasing clock pressure. Second, in Sec.~\ref{subsec:unconstrained_benchmark}, we evaluate out-of-sample ternary probability calibration across nearly two million unconstrained pairings spanning arbitrary skill mismatches.

\subsection{Equal-rating draw dynamics across time controls}
\label{subsec:equal_rating_fit}

To test both the baseline U-shaped prediction and its systematic deformation under tighter clocks, we extract games from the November 2026 Lichess standard rated archive \citep{LichessDatabase} across three zero-increment time controls spanning decreasing thinking budgets: Rapid ($10+0$, ten minutes per side) and two Blitz formats ($5+0$ and $3+0$, five and three minutes per side, respectively). To eliminate non-competitive artifacts, we discard games involving bot accounts, aborted games, and games terminated by player disconnection.

For each time control, we partition the Lichess rating spectrum from $700$ to $2400$ into $17$ contiguous bins of width $100$ rating points: $[700, 800), [800, 900), \dots, [2300, 2400)$. Because binning unrestricted pairings solely by their arithmetic mean rating $\bar{R} = (R_W + R_B)/2$ would confound absolute skill with pairing dispersion (artificially reducing observed draw frequencies whenever $|R_W - R_B|$ is large), we isolate the one-dimensional equal-rating slice $r_i = r_j = r$ directly by admitting a game into bin $k$ if and only if both white and black hold ratings within that same $100$-point interval. This ensures $|R_W - R_B| < 100$ in all cases (and typically much smaller). Within every rating bin and time control, we draw a uniform random sample of $N = 5{,}000$ games ($85{,}000$ games per format), providing uniform statistical precision across the entire rating span with binomial standard error $\mathrm{SE}(\hat{p}_k) = \sqrt{\hat{p}_k(1 - \hat{p}_k)/N}$ for the observed draw frequency $\hat{p}_k = n_{\mathrm{draw}, k} / N$.

\begin{figure}[!htbp]
\centering
\includegraphics[width=0.7\textwidth,height=0.82\textheight,keepaspectratio]{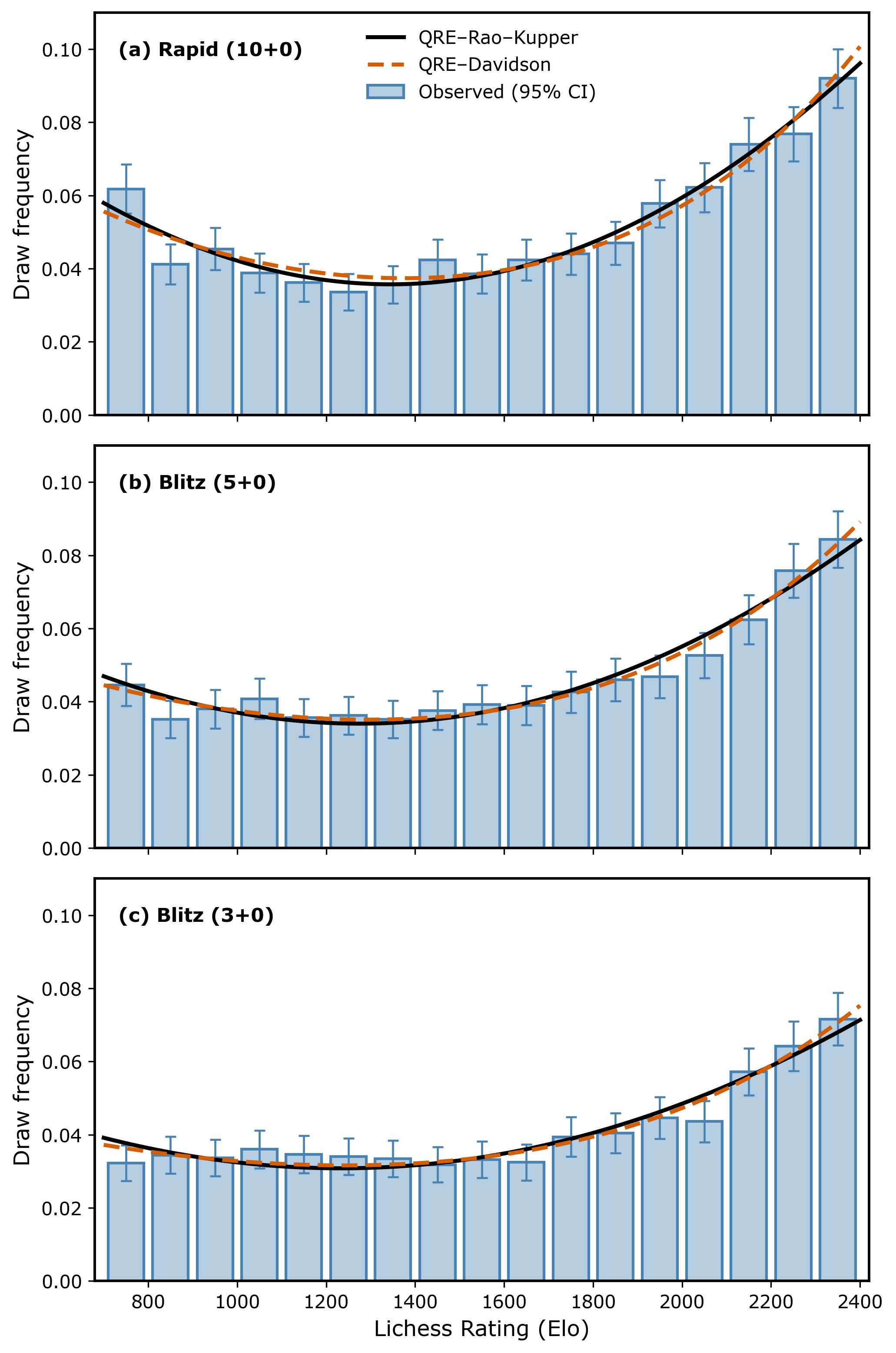}
\caption{Observed equal-bin draw frequencies with $95\%$ binomial confidence intervals alongside the fitted QRE--Rao--Kupper (solid black) and QRE--Davidson (dashed orange) analytical curves derived from Eqs.~\eqref{eq:prob_draw_equal_rating} and \eqref{eq:psi_full} across decreasing time controls: (a) Rapid ($10+0$), (b) Blitz ($5+0$), and (c) Blitz ($3+0$).}
\label{fig:draw_fits}
\end{figure}

As shown in Figure~\ref{fig:draw_fits}, empirical draw frequencies depart markedly from the constant-rate assumption implicit in classical Elo-type systems and confirm the predicted interplay between skill regimes and thinking time. In the ten-minute Rapid format ($10+0$, Figure~\ref{fig:draw_fits}a), where players have sufficient time to reach natural board terminations, draw frequencies follow a clear U-shaped trajectory, dropping from $\approx 6.2\%$ in the $700$--$800$ bin to an interior minimum of $\approx 3.4\%$ around $1200$--$1300$ rating points before climbing convexly to $\approx 9.2\%$ in the $2300$--$2400$ tier. Moving to tighter clocks progressively compresses this profile in accordance with clock truncation. On the low-skill left branch, reducing the thinking budget to five minutes ($5+0$, Figure~\ref{fig:draw_fits}b) lowers the $700$--$800$ draw rate to $\approx 4.5\%$, while three-minute Blitz ($3+0$, Figure~\ref{fig:draw_fits}c) flattens the novice uptick almost completely ($\approx 3.3\%$ at $700$--$800$, matching the $\approx 3.2\%$--$3.5\%$ plateau across $800$--$1600$). On the high-skill right branch, faster move execution allows the upward blunder-avoidance trend to persist across all three formats, though time-scramble blunders and endgame flaggings moderate the $2300$--$2400$ draw rate from $\approx 9.2\%$ ($10+0$) to $\approx 8.5\%$ ($5+0$) and $\approx 7.2\%$ ($3+0$).

Mapping each bin midpoint $R_k$ to $r_k = x_k$ via Eq.~\eqref{eq:lichess_logit_map} and fitting the equal-rating draw probability curves in Eq.~\eqref{eq:prob_draw_equal_rating} coupled with Eq.~\eqref{eq:diagonal} via nonlinear least squares over $(d_0, \alpha, \eta)$ confirms that both game-theoretic models closely track the empirical distributions within their $95\%$ confidence intervals across all three formats (Figure~\ref{fig:draw_fits}). Along this equal-rating slice, the two models produce nearly identical curves, differing only slightly: QRE--Rao--Kupper reaches a slightly lower minimum around $1200$--$1400$ in Rapid play, whereas QRE--Davidson rises a bit more steeply at the $2200$--$2400$ tier and remains flatter at low ratings in fast Blitz.

\subsection{Out-of-sample calibration on unconstrained pairings}
\label{subsec:unconstrained_benchmark}

While the stratified equal-rating analysis in Sec.~\ref{subsec:equal_rating_fit} isolates the diagonal $r_i = r_j$ without parametric confounding, live matchmaking pools span unconstrained skill differences ($\Delta r \neq 0$). To evaluate ternary probability calibration across the full two-dimensional rating space $(r_W, r_B)$ and compare our two-regime formulations against constant-tie baselines and the log-linear Davidson model of \citet{Glickman2025a}, we analyze an unrestricted sample of $2$ million rated Lichess games played during November 2026 in the Rapid ($10+0$) format. Removing aborted games and uncalibrated accounts sitting at the exact $R_0 = 1500$ initialization anchor yields $1{,}961{,}580$ valid games, which we split chronologically into an initial $50\%$ training set and a held-out $50\%$ test set.

Rather than jointly re-estimating hundreds of thousands of sparse player parameters on a static sample, we condition on pre-game platform ratings via $r_k = \gamma x_k$ ($k \in \{W, B\}$), fitting the scale multiplier $\gamma > 0$ alongside the structural tie parameters via maximum likelihood on the training set. Calibrating $\gamma$ per model accounts both for dispersion differences between dynamic Glicko-2 ratings and static paired-comparison logits, and for the distinct decisive log-odds scaling of the Rao--Kupper and Davidson families discussed in Sec.~\ref{subsec:rk_vs_davidson}. Furthermore, while QRE--Davidson embeds $d(r_W, r_B)$ from Eq.~\eqref{eq:psi_full} directly into Eq.~\eqref{eq:probs_d} without domain restrictions, on unconstrained pairings the raw additive propensity $d(r_W, r_B)$ in Eq.~\eqref{eq:psi_full} can become negative in heavily mismatched games between a high-rated player ($r_i \gg 0$, where conversion failure vanishes) and a novice ($r_j \ll 0$). To ensure strict global positivity in Eq.~\eqref{eq:probs_rk} across all $(r_W, r_B) \in \mathbb{R}^2$ while preserving the exact high-precision asymptotic relation $d_+ \approx d$ for $d \gg 1$, we map the Rao--Kupper threshold through a smooth softplus link, $d_+(r_W, r_B) = \ln(1 + e^{d(r_W, r_B)}) > 0$, for both constant and QRE Rao--Kupper specifications.

\begin{table}[!htbp]
\centering
\small
\setlength{\tabcolsep}{7pt}
\caption{Maximum-likelihood structural parameters trained on $N_{\mathrm{train}} = 980{,}790$ unconstrained games, expressed on each model's native latent scale $r_k = \hat{\gamma} x_k$, alongside the implied equal-rating draw minimum $R_{\mathrm{Elo}}^*$.}
\label{tab:unconstrained_params}
\begin{tabular}{lccccc}
\toprule
Model & $\hat{\gamma}$ & $\hat{d}_0$ & $\hat{\beta}_1$ or $\hat{\alpha}$ & $\hat{\eta}$ & $R_{\mathrm{Elo}}^*$ \\
\midrule
Constant Rao--Kupper    & 0.5359 & $-2.3513$ & --     & --     & --     \\
Constant Davidson       & 0.5663 & $-2.3600$ & --     & --     & --     \\
Glickman (Log-Linear D) & 0.5663 & $-2.3540$ & 0.0616 & --     & --     \\
QRE--Rao--Kupper        & 0.5351 & $-3.1671$ & 0.5695 & 0.9581 & 1370.5 \\
QRE--Davidson           & 0.5636 & $-3.1750$ & 0.5396 & 0.9070 & 1369.4 \\
\bottomrule
\end{tabular}
\end{table}

\begin{table}[!htbp]
\centering
\small
\setlength{\tabcolsep}{7pt}
\caption{Out-of-sample negative log-likelihood (NLL), ternary Brier score, and paired per-game NLL differences relative to Glickman's log-linear Davidson model ($\Delta\mathrm{NLL} = \mathrm{NLL}_{\mathrm{model}} - \mathrm{NLL}_{\mathrm{Glickman}}$, with paired standard errors and $z$-scores) on the held-out test set.}
\label{tab:unconstrained_overall}
\begin{tabular}{lccccc}
\toprule
Model & Test NLL & Brier Score & $\Delta\mathrm{NLL}$ ($\times 10^{-4}$) & SE ($\times 10^{-4}$) & $z$-score \\
\midrule
Constant Rao--Kupper    & 0.83331 & 0.53083 & $+1.42$ & $0.20$ & $+7.15$ \\
Constant Davidson       & 0.83326 & 0.53080 & $+0.97$ & $0.17$ & $+5.88$ \\
Glickman (Log-Linear D) & 0.83316 & 0.53079 & $0.00$  & --     & --      \\
QRE--Rao--Kupper        & 0.83261 & \textbf{0.53072} & $-5.59$ & $0.39$ & $-14.23$ \\
QRE--Davidson           & \textbf{0.83256} & 0.53073 & $\mathbf{-6.08}$ & $\mathbf{0.35}$ & $\mathbf{-17.21}$ \\
\bottomrule
\end{tabular}
\end{table}

Tables~\ref{tab:unconstrained_params} and \ref{tab:unconstrained_overall} report the fitted structural parameters and out-of-sample predictive metrics across all five models. As shown in Table~\ref{tab:unconstrained_params}, both two-regime game-theoretic formulations recover physically consistent estimates satisfying $\hat{\eta} > \hat{\alpha} > 0$, with high-skill blunder-avoidance slopes lying inside their theoretical QRE bounds, and locating the interior draw minimum at $R_{\mathrm{Elo}}^* \approx 1370$. On the held-out test set (Table~\ref{tab:unconstrained_overall}), Glickman's log-linear Davidson model improves significantly over both constant-tie baselines, confirming the value of strength-dependent tie modeling. Incorporating the two-regime QRE mechanism, however, yields a far larger improvement over Glickman for both QRE--Rao--Kupper ($z = -14.23$) and QRE--Davidson ($z = -17.21$), with QRE--Davidson achieving the best overall calibration and outperforming QRE--Rao--Kupper in a direct paired test ($z = -4.41$, $p = 1.0 \times 10^{-5}$) without requiring an auxiliary positivity mapping.

\begin{figure}[!htbp]
\centering
\includegraphics[width=0.7\textwidth,height=0.82\textheight,keepaspectratio]{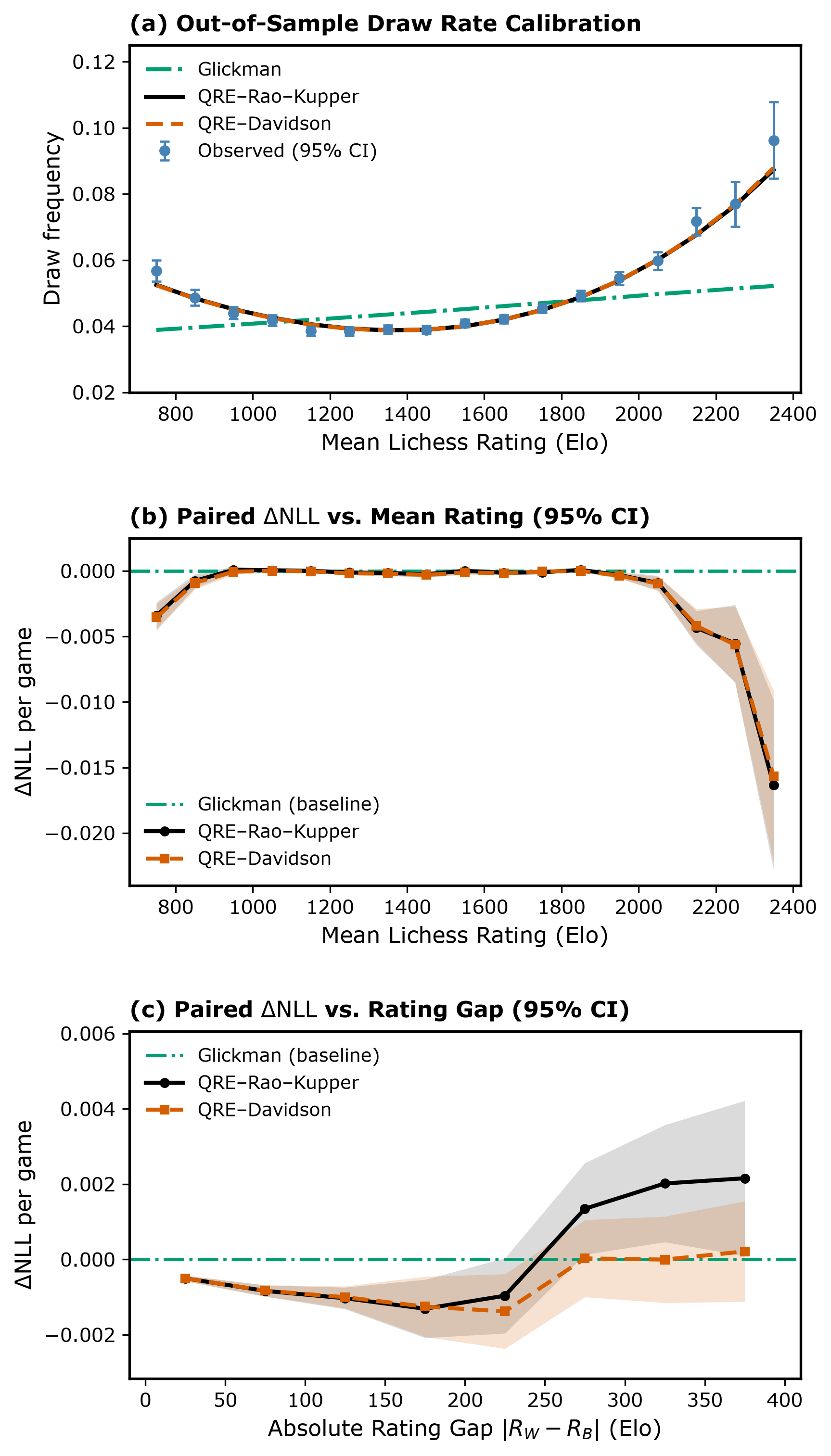}
\caption{Out-of-sample evaluation across $N_{\mathrm{test}} = 980{,}790$ unconstrained rated games. (a) Observed draw frequencies with $95\%$ binomial confidence intervals versus mean predicted draw probabilities across $100$-point mean-rating bins $\bar{R} = (R_W + R_B)/2$ for Glickman's log-linear Davidson model, QRE--Rao--Kupper, and QRE--Davidson. (b) Paired per-game negative log-likelihood difference $\Delta\mathrm{NLL} = \mathrm{NLL}_{\mathrm{model}} - \mathrm{NLL}_{\mathrm{Glickman}}$ ($95\%$ confidence bands) as a function of mean rating $\bar{R}$. (c) Paired $\Delta\mathrm{NLL}$ ($95\%$ confidence bands) across $50$-point bins of the absolute rating gap $|\Delta R| = |R_W - R_B|$. Negative values in (b) and (c) indicate superior out-of-sample probability calibration relative to Glickman.}
\label{fig:unconstrained_cal}
\end{figure}

Panels~(a) and (b) of Figure~\ref{fig:unconstrained_cal} together with Table~\ref{tab:regime_slices} explain why the two-regime formulation outperforms a monotonic log-linear mean across both tails of the skill distribution. When a single linear slope $\beta_1 \bar{r}$ is fitted across an online pool spanning beginners and masters, elevated conversion-failure draws below $1200$ rating points pull the global slope down to $\hat{\beta}_1 = 0.0616$, which is nearly an order of magnitude shallower than the high-skill QRE slope $\hat{\alpha} \approx 0.54$ (Figure~\ref{fig:unconstrained_cal}a). As detailed in Table~\ref{tab:regime_slices}, this single-slope compromise degrades calibration at both extremes: in the low-skill regime ($\bar{R} < 1200$), Glickman's positive slope underpredicts beginner draws and performs worse than constant-tie baselines, while in the high-skill regime ($\bar{R} \ge 2000$), the flattened linear trend severely underpredicts master-level draw rates. By decoupling low-skill conversion capacity ($\eta$) from high-skill blunder avoidance ($\alpha$), QRE--Davidson and QRE--Rao--Kupper match Glickman across intermediate ratings ($1200$--$1800$) while achieving pronounced calibration gains across both the low-skill left branch and the high-skill right branch (Figure~\ref{fig:unconstrained_cal}b).

\begin{table}[!htbp]
\centering
\small
\setlength{\tabcolsep}{6pt}
\caption{Regime-sliced out-of-sample negative log-likelihood across diagnostic subsets of the held-out test set, partitioned by mean rating $\bar{R} = (R_W + R_B)/2$ and absolute rating gap $|\Delta R| = |R_W - R_B|$.}
\label{tab:regime_slices}
\begin{tabular}{lcccccc}
\toprule
Test Subset & $N_{\mathrm{games}}$ & Const.\ RK & Const.\ D & Glickman & QRE--RK & QRE--D \\
\midrule
All test games                    & $980{,}790$ & 0.83331 & 0.83326 & 0.83316 & 0.83261 & \textbf{0.83256} \\
Low skill ($\bar{R} < 1200$)      & $249{,}226$ & 0.83360 & 0.83353 & 0.83406 & 0.83301 & \textbf{0.83293} \\
High skill ($\bar{R} \ge 2000$)   & $55{,}134$  & 0.87900 & 0.87880 & 0.87592 & \textbf{0.87222} & 0.87227 \\
Mismatched ($|\Delta R| \ge 200$) & $37{,}449$  & 0.67152 & \textbf{0.67092} & 0.67112 & 0.67277 & 0.67138 \\
\bottomrule
\end{tabular}
\end{table}

Finally, Figure~\ref{fig:unconstrained_cal}c and the mismatched pairing slice ($|\Delta R| \ge 200$) in Table~\ref{tab:regime_slices} directly probe the off-diagonal structural differences derived in Sec.~\ref{subsec:rk_vs_davidson}. Across close and moderately mismatched pairings up to $|\Delta R| \approx 225$, both QRE models steadily outperform Glickman's log-linear specification, with their calibration gain increasing as the rating gap grows from $0$ to $200$ points (Figure~\ref{fig:unconstrained_cal}c). 
Beyond $|\Delta R| \approx 250$, however, the two link families diverge sharply: QRE--Rao--Kupper shows a clear NLL penalty due to its overly steep $e^{-\Delta r}$ draw decay under wide skill mismatches. By contrast, QRE--Davidson remains statistically aligned with Glickman's baseline even at gaps of $250$--$400$ Elo points, confirming that Davidson's geometric-mean $e^{-\Delta r / 2}$ scaling yields more realistic probabilities for draws relative to weaker-player wins.
The slight remaining edge of Constant Davidson and Glickman over QRE--Davidson on extreme mismatches ($|\Delta R| \ge 200$) likely reflects the higher prevalence of volatile or provisionally calibrated accounts in unusually wide online pairings, for whom the soft-minimum penalty $-\ln\cosh(\alpha \Delta r / 2)$ marginally underpredicts residual draw frequency. We also emphasize that conditioning on pre-game Glicko-2 ratings evaluates static conditional outcome calibration rather than end-to-end rating trajectories. Assessing how non-zero-sum draw updates dynamically anchor latent ratings over sequential match histories remains an avenue for future work.

\section{Conclusion}
\label{sec:conclusion}

Classical Elo-type rating systems achieve simplicity by compressing ternary match results into a scalar expected score, leaving win, draw, and loss probabilities unidentifiable and enforcing rating-invariant draw adjustments across all skill tiers. In this article, we addressed these limitations by coupling classical paired-comparison models with behavioral game theory. Starting from asymptotic boundary conditions for zero-sum games that are drawn under optimal play, we derived a unified, closed-form, two-regime draw-propensity function $d(r_i, r_j)$ from quantal response equilibrium and sequential endgame conversion dynamics, showing that it extends both the cumulative logistic framework of \citet{RaoKupper1967} and the multinomial geometric-mean framework of \citet{Davidson1970}. The resulting expression captures the structural duality between high-skill mutual blunder avoidance (governed by a smooth soft-minimum of player ratings) and low-skill conversion capacity (governed by a smooth soft-maximum), producing a U-shaped equal-rating draw profile with a unique interior minimum at $r^*$ and recovering the log-linear strength-dependent Davidson model of \citet{Glickman2025a} in the high-conversion, small-mismatch limit.

Comparing the two resulting rating systems and their exact gradient-based updates highlighted both shared strengths and distinct off-diagonal behaviors. Both models break the translation invariance of classical Bradley--Terry and Elo models, providing an intrinsic physical rating anchor that resists artificial pool-wide inflation and deflation, and both naturally reverse the sign of equal-rating draw adjustments across $r^*$. Between the two families, QRE--Rao--Kupper retains a direct performance-margin interpretation that extends naturally to Gaussian systems like TrueSkill, whereas QRE--Davidson operates natively over $d(r_i, r_j) \in \mathbb{R}$ without positivity constraints, collapses online rating updates into a single unified score-plus-draw-surprise rule, keeps conditional decisive win probabilities invariant to draw propensity, and maintains realistic probabilities for draws relative to weaker-player wins under wide skill mismatches.

Our two-stage empirical evaluation on online Lichess games confirmed these theoretical predictions. Across stratified equal-rating pairings in Rapid and Blitz formats, both models accurately reproduced the U-shaped draw trajectory as well as the asymmetric clock-truncation effect that flattens the low-skill conversion-failure branch under tighter time controls. In out-of-sample evaluation across nearly two million unconstrained Rapid pairings, both two-regime formulations significantly outperformed constant-tie baselines and Glickman's log-linear Davidson specification. Crucially, decoupling low-skill conversion capacity ($\eta$) from high-skill blunder avoidance ($\alpha$) prevents elevated beginner draw rates from flattening the global high-skill slope, yielding substantial calibration gains across both tails of the rating spectrum. Moreover, QRE--Davidson achieved the best overall out-of-sample likelihood and outperformed QRE--Rao--Kupper both overall and on heavily mismatched pairings without requiring an auxiliary softplus positivity mapping.

Several natural extensions merit further investigation. First, while our online update rules operate as point-estimate stochastic gradients with a fixed step size $K$, embedding the models' likelihoods within a dynamic Bayesian state-space filter (analogous to Glicko \citep{Glickman1999}, TrueSkill \citep{HerbrichEtAl2006}, or \citet{Glickman2025b}) would track time-varying rating uncertainty and adaptive step sizes alongside skill-dependent draw probabilities. Second, while our unconstrained benchmark evaluated static conditional probability calibration using pre-game Glicko-2 platform ratings as covariates, running end-to-end sequential rating replay from raw match histories will test how the non-zero-sum gradient updates in Eqs.~\eqref{eq:update_rk_i}--\eqref{eq:update_d} dynamically anchor population rating drift and reshape individual rating trajectories over time. Third, because the intercept $d_0$ reflects the effective number of critical non-book decisions while $\alpha$ and $\eta$ capture time-constrained search and conversion precision, fitting $(d_0, \alpha, \eta)$ systematically across finer time controls and randomized-opening variants (such as Chess960) offers a structural basis for calibrating cross-format rating pools. Finally, because our asymptotic boundary conditions rest on convergence to a game-theoretic draw, the same two-regime framework extends naturally beyond chess to other zero-sum games that are either proven or strongly believed to be drawn under optimal play, such as checkers.

\section*{Data availability}
All games analyzed in this study are publicly available from the Lichess Open Database \citep{LichessDatabase}. Analysis scripts and extracted summary subsets are available from the author upon reasonable request.

\section*{Acknowledgments}
The author thanks Jeff Sonas and Mark E. Glickman for helpful correspondence and insightful comments on an earlier version of this manuscript.

\bibliographystyle{plainnat}
\bibliography{references}

@article{AmeliEtAl2025,
  author  = {Ameli, Siavash and Zhuang, Siyuan and Stoica, Ion and Mahoney, Michael W.},
  title   = {A Statistical Framework for Ranking {LLM}-Based Chatbots},
  journal = {The Thirteenth International Conference on Learning Representations},
  year    = {2024},
  doi     = {10.48550/arxiv.2412.18407}
}

@article{BakerScarf2020,
  author  = {Baker, Rose and Scarf, Philip},
  title   = {Modifying {Bradley--Terry} and other ranking models to allow ties},
  journal = {IMA Journal of Management Mathematics},
  year    = {2020},
  volume  = {32},
  pages   = {451--463},
  doi     = {10.1093/imaman/dpaa027}
}

@article{BradleyTerry1952,
  author  = {Bradley, Ralph Allan and Terry, Milton E.},
  title   = {Rank Analysis of Incomplete Block Designs: I. The Method of Paired Comparisons},
  journal = {Biometrika},
  year    = {1952},
  volume  = {39},
  number  = {3/4},
  pages   = {324--345},
  doi     = {10.2307/2334029}
}

@article{Davidson1970,
  author  = {Davidson, Roger R.},
  title   = {On Extending the {Bradley-Terry} Model to Accommodate Ties in Paired Comparison Experiments},
  journal = {Journal of the American Statistical Association},
  year    = {1970},
  volume  = {65},
  number  = {329},
  pages   = {317--328},
  doi     = {10.1080/01621459.1970.10481082}
}

@book{Elo1978,
  author    = {Elo, Arpad E.},
  title     = {The Rating of Chessplayers, Past and Present},
  publisher = {Arco Publishing},
  address   = {New York},
  year      = {1978},
  isbn      = {9780668047210}
}

@article{Glickman1999,
  author  = {Glickman, Mark E.},
  title   = {Parameter Estimation in Large Dynamic Paired Comparison Experiments},
  journal = {Journal of the Royal Statistical Society Series C: Applied Statistics},
  year    = {1999},
  volume  = {48},
  number  = {3},
  pages   = {377--394},
  doi     = {10.1111/1467-9876.00159}
}

@inproceedings{HerbrichEtAl2006,
  author    = {Herbrich, Ralf and Minka, Tom and Graepel, Thore},
  title     = {{TrueSkill}\texttrademark: A {Bayesian} Skill Rating System},
  booktitle = {Advances in Neural Information Processing Systems 19},
  editor    = {Sch\"{o}lkopf, B. and Platt, J. and Hoffman, T.},
  publisher = {MIT Press},
  year      = {2007},
  pages     = {569--576},
  doi     = {10.7551/mitpress/7503.003.0076}
}

@article{McKelveyPalfrey1995,
  author  = {McKelvey, Richard D. and Palfrey, Thomas R.},
  title   = {Quantal Response Equilibria for Normal Form Games},
  journal = {Games and Economic Behavior},
  year    = {1995},
  volume  = {10},
  number  = {1},
  pages   = {6--38},
  doi     = {10.1006/game.1995.1023}
}

@article{RaoKupper1967,
  author  = {Rao, P. V. and Kupper, L. L.},
  title   = {Ties in Paired-Comparison Experiments: A Generalization of the {Bradley-Terry} Model},
  journal = {Journal of the American Statistical Association},
  year    = {1967},
  volume  = {62},
  number  = {317},
  pages   = {194--204},
  doi     = {10.1080/01621459.1967.10482901}
}

@misc{Labelle2016,
  author       = {Labelle, Fran\c{c}ois},
  title        = {Statistics on Random Chess Games},
  year         = {2016},
  howpublished = {\url{https://wismuth.com/chess/random-games.html}},
  note         = {{M}onte Carlo analysis of $2.928 \times 10^{10}$ uniformly random legal chess games}
}

@inproceedings{Zermelo1913,
  author    = {Zermelo, Ernst},
  title     = {\"{U}ber eine Anwendung der Mengenlehre auf die Theorie des Schachspiels},
  booktitle = {Proceedings of the Fifth International Congress of Mathematicians},
  volume    = {2},
  pages     = {501--504},
  year      = {1913},
  publisher = {Cambridge University Press}
}

@article{Shannon1950,
  author  = {Shannon, Claude E.},
  title   = {Programming a Computer for Playing Chess},
  journal = {The London, Edinburgh, and Dublin Philosophical Magazine and Journal of Science},
  series  = {7},
  volume  = {41},
  number  = {314},
  pages   = {256--275},
  year    = {1950},
  doi     = {10.1080/14786445008521796}
}

@phdthesis{Allis1994,
  author  = {Allis, L. Victor},
  title   = {Searching for Solutions in Games and Artificial Intelligence},
  school  = {University of Limburg},
  address = {Maastricht, The Netherlands},
  year    = {1994},
  isbn    = {9090074880}
}

@article{SchaefferEtAl2007,
  author  = {Schaeffer, Jonathan and Burch, Neil and Bj\"{o}rnsson, Yngvi and Kishimoto, Akihiro and M\"{u}ller, Martin and Lake, Robert and Lu, Paul and Sutphen, Steve},
  title   = {Checkers Is Solved},
  journal = {Science},
  volume  = {317},
  number  = {5844},
  pages   = {1518--1522},
  year    = {2007},
  doi     = {10.1126/science.1144079}
}

@misc{LichessDatabase,
  author       = {{Lichess}},
  title        = {Lichess Open Database},
  year         = {2026},
  howpublished = {\url{https://database.lichess.org}},
  note         = {Standard rated chess games archive, November 2026}
}

@article{Glickman2025a,
  title={Paired comparison models with strength-dependent ties and order effects},
  author={Glickman, Mark E},
  journal={Statistical Modelling},
  volume={26},
  number={5},
  pages={476--499},
  year={2026},
  publisher={SAGE Publications, Sage India: New Delhi, India}
}

@article{Glickman2025b,
    author = {Mark E. Glickman},
    title = {Rating Competitors in Games with Strength-Dependent Tie Probabilities},
    journal = {Journal of Data Science},
    volume = {24},
    number = {4},
    year = {2026},
    pages = {646--665},
    doi = {10.6339/25-JDS1209},
    issn = {1680-743X},
    publisher = {School of Statistics, Renmin University of China}
}

@inproceedings{DiFattaEtAl2009,
  author    = {Di Fatta, Giuseppe and Haworth, Guy McC. and Regan, Kenneth W.},
  title     = {Skill rating by {B}ayesian inference},
  booktitle = {2009 IEEE Symposium on Computational Intelligence and Data Mining},
  pages     = {89--94},
  year      = {2009},
  publisher = {IEEE},
  doi       = {10.1109/cidm.2009.4938634}
}

@inproceedings{ReganHaworth2011,
  author    = {Regan, Kenneth and Haworth, Guy},
  title     = {Intrinsic Chess Ratings},
  booktitle = {Proceedings of the AAAI Conference on Artificial Intelligence},
  volume    = {25},
  pages     = {834--839},
  year      = {2011},
  doi       = {10.1609/aaai.v25i1.7951}
}

@incollection{ReganEtAl2012,
  author    = {Regan, Kenneth W. and Macieja, Bartlomiej and Haworth, Guy McC.},
  title     = {Understanding Distributions of Chess Performances},
  booktitle = {Lecture Notes in Computer Science},
  pages     = {230--243},
  year      = {2012},
  publisher = {Springer Berlin Heidelberg},
  doi       = {10.1007/978-3-642-31866-5_20}
}

\end{document}